%% file: main.tex
\documentclass[11pt,a4paper]{article}
\usepackage[margin=24mm]{geometry}
\usepackage[T1]{fontenc}
\usepackage{lmodern,microtype,amsmath,amssymb,graphicx,booktabs,array}
\usepackage[font=small,labelfont=bf]{caption}
\usepackage[section]{placeins}
\usepackage[numbers,sort&compress]{natbib}
\usepackage[colorlinks=true,allcolors=blue]{hyperref}
\graphicspath{{figures/}}
\newcommand{\tr}{\operatorname{tr}}
\newcommand{\E}{\mathcal{E}}
\title{Optimal design of free-energy perturbation networks using an optoelectronic Ising machine}
\input{authors.tex}
\date{}

\begin{document}
\maketitle
\begin{abstract}
For a fixed budget of free-energy perturbation (FEP) calculations, the choice of molecular transformations determines the precision of the resulting free-energy estimates. We design the network in two stages using an optoelectronic Ising machine based on an optoelectronic parametric oscillator (OEPO). A quadratic unconstrained binary optimization (QUBO) model adds links to a spanning tree so that every transformation lies on a cycle. A second QUBO selects batches of exchanges by accounting for conflicts and changes in their joint benefit. For 100 TYK2 ligands and 150 transformations, we estimated edge precisions from molecular similarity. A-optimal refinement reduced the model's total variance by 36.0\% and its network-dependent component by 59.0\%. D-optimal refinement increased the log determinant of the information matrix from 9.179 to 23.846. At matched variance thresholds, Ising-assisted initialization followed by classical joint refinement was $20.2\times$ and $472.6\times$ faster than Fedorov exchange (GPU) for 100 and 200 ligands, respectively. For 200 ligands at matched iteration budgets, the OEPO-assisted workflow achieved lower total variance and a higher log determinant than D-Wave Hybrid while reducing recorded computation time by 85.8\% for A-optimal design and 88.1\% for D-optimal design.

\end{abstract}\par\noindent\textbf{Keywords:} Free-energy perturbation; network design; optimal experimental design; optoelectronic Ising machine; QUBO.

\section{Introduction}
Relative binding free-energy (RBFE) calculations based on free-energy perturbation (FEP) are widely used to predict relative binding affinities and to guide lead optimization \cite{wang2015,cournia2017}. Before running simulations, researchers must choose which pairs of ligands to interconvert. A series of $n$ ligands admits $q=n(n-1)/2$ possible pairs. Even a series of 100 ligands offers 4,950 transformations, of which the budget in this study permits only 150. Before connectivity and cycle constraints are imposed, this leaves $\binom{4950}{150}\approx 2.8\times10^{290}$ possible edge sets. The choice of transformations determines how precisely the network can resolve binding free energies across the series.

A connected network links each ligand to a reference molecule whose measured binding free energy sets the absolute scale. Placing every transformation on a cycle preserves connectivity if any one calculation fails. Cycles also allow thermodynamic consistency checks and correction of noisy RBFE estimates \cite{wang2013rest}. Among networks that meet these requirements, A-optimal design minimizes the sum of the individual free-energy estimation variances. D-optimal design maximizes the log determinant of the information matrix, thereby minimizing the determinant of the joint covariance matrix \cite{kiefer1959,yang2020}. These criteria can favor different transformations even when the number of calculations is fixed.

LOMAP automates the construction of transformation networks \cite{lomap2013}. HiMap combines molecular similarity, clustering and optimal design, while Konnektor provides modular tools for graph construction \cite{himap2023,konnektor2024}. Related approaches allocate simulation effort among selected free-energy differences \cite{diffnet2019,li2022network}. Yang et al.\ applied Fedorov exchange to A- and D-optimal network design \cite{yang2020}. At each iteration, this approach evaluates the gain from replacing one selected edge with an unselected edge. A full scan of a network with $m$ edges requires $m(q-m)$ evaluations. Selecting several replacements together poses a further problem because exchanges can compete for an edge or change one another's gains.

We formulate two decisions as quadratic unconstrained binary optimization (QUBO) problems. The first selects links that close cycles around the edges of a maximum-weight spanning tree \cite{tree2017}. The second assigns a binary variable to each proposed exchange. Its pairwise terms penalize conflicting choices and correct the gain predicted by adding individual scores. This allows the solver to choose several exchanges in one step. Each binary decision maps to an Ising spin \cite{lucas2014,mohseni2022}. In an Ising machine based on an optoelectronic parametric oscillator (OEPO), two microwave phases encode the spin states and programmable electronic feedback couples the spins \cite{oepo2020,cen2022oepo,opto2026}.

We accept a batch only when the resulting network improves the original design criterion and satisfies the topology constraints. Using TYK2 ligand sets, we examine how the objective shapes network topology, how the time to reach a common variance threshold changes with network size, and how OEPO and D-Wave Hybrid perform on the same design task.

\section{Methods}
We design FEP networks in two stages (Fig.~\ref{fig:workflow}a). First, we add links to a maximum-weight spanning tree to obtain a bridgeless network, which remains connected after removal of any single edge. Second, we select batches of edge exchanges to improve the A- or D-optimality criterion. We formulate each selection problem as a QUBO and accept a batch only if it improves the original objective, preserves the edge count and keeps the network connected and bridgeless.

\subsection{Network representation and design objective}
We represent a ligand set by an undirected candidate graph. An edge $e=(i,j)$ represents an RBFE calculation with predicted free-energy difference $y_e=b_e^{\mathsf T}g+\epsilon_e$. Here $g$ contains the unknown true ligand binding free energies in the observation model, $b_e=e_i-e_j$ fixes the orientation so that $b_e^{\mathsf T}g=g_i-g_j$, and $\epsilon_e$ is the prediction error. With independent observation errors of precision $w_e$ and a reference measurement of precision $\gamma$, the selected edge set $\E$ defines
\begin{equation}
M(\E)=\gamma e_r e_r^{\mathsf T}+\sum_{e\in\E}w_e b_e b_e^{\mathsf T},\qquad C(\E)=M(\E)^{-1}.
\label{eq:information}
\end{equation}
The reference molecule $r$ fixes the additive ambiguity in free energies through its reference measurement. Positive weights and a connected graph make $M$ positive definite. We seek
\begin{equation}
\min_{\E}\ F(\E),\qquad |\E|=m,\quad (V,\E)\text{ connected and bridgeless},
\end{equation}
where $F_A=\tr C$ or $F_D=-\log\det M$. D-directed results are reported as $D_{\rm info}=\log\det M$, so larger values indicate improvement. With a single reference measurement, each free-energy estimate inherits the same reference variance $1/\gamma$. Thus $F_A=n/\gamma+\sum_{i\ne r}\operatorname{Var}(\hat g_i-\hat g_r)$. Only the second term depends on the selected edges.

The edge budget $m$ fixes the number of planned FEP calculations.

\subsection{Constructing a bridgeless network by tree augmentation}
We construct a maximum-weight spanning tree $T$ on $n$ ligands using Kruskal's algorithm (Supplementary Section~S1). Starting from a greedy cover of its edges, we add high-weight non-tree links to the candidate set $L$ until $|L|=n+2$. The vector $x\in\{0,1\}^{|L|}$ selects links from $L$. In the matrix $B\in\{0,1\}^{(n-1)\times |L|}$, $B_{te}=1$ if the unique tree path joining the endpoints of link $e$ contains tree edge $t$, and zero otherwise. Covering the tree within the budget of $k=m-(n-1)$ additional links requires
\begin{equation}
Bx\geq\mathbf1,\qquad \mathbf1^{\mathsf T}x=k.
\label{eq:coverage}
\end{equation}
Each selected link closes a cycle, and the first constraint places every tree edge on at least one such cycle. We assign link costs $c_e=1-w_e/\max_{f\in L}w_f$. After fixing mandatory links and removing redundant rows, we reuse $B,x,c,k$ for the reduced problem, with $k$ decreased by the number of fixed links. A binary encoding of the nonnegative integer slack $u_t$ gives
\begin{equation}
H_{\rm cover}=c^{\mathsf T}x+P(\mathbf1^{\mathsf T}x-k)^2+P\sum_t[(Bx)_t-1-u_t]^2,
\label{eq:qubo}
\end{equation}
with $P=1+\sum_e|c_e|$. A unit constraint violation thus costs more than the full range of the linear objective. After solving the QUBO, we restore fixed links and check Eq.~\eqref{eq:coverage} on the original candidate set. Only connected, bridgeless networks with $m$ edges enter refinement. Supplementary Section~S2 details the decoding checks and handling of infeasible samples.

\begin{figure}[!htbp]
\centering\includegraphics[width=\linewidth]{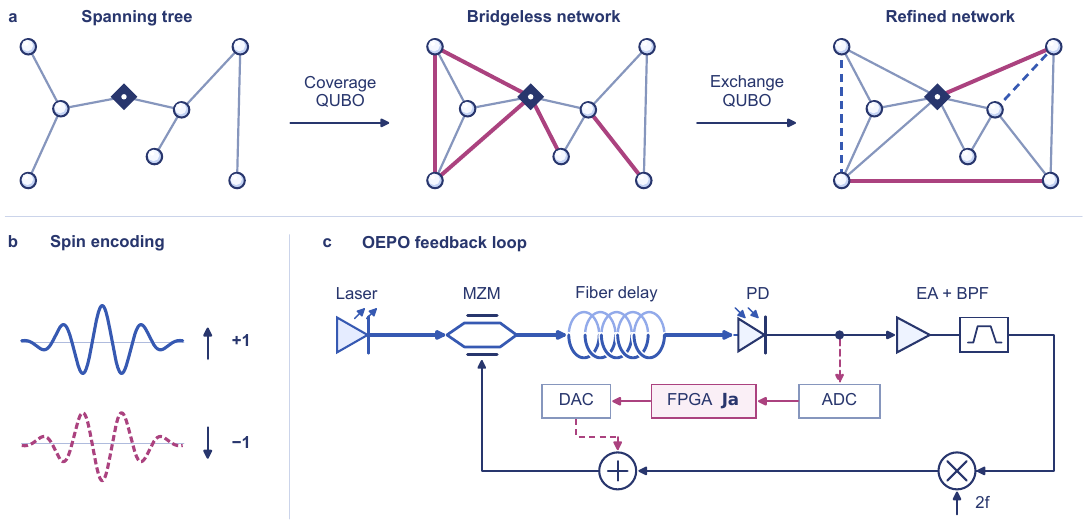}
\caption{\textbf{Network design and optoelectronic spin encoding.} (a) The first eight TYK2 ligands in the 100-ligand set illustrate the two selection steps. The diamond marks the reference. Five links close cycles around the tree edges. Exchanging two links reduces total variance $A$ from 28.705 to 25.693 while retaining 12 edges. Thick berry-purple lines mark additions and blue dashes mark removals relative to the preceding network. (b) Opposite microwave phases encode the two spin states. (c) The OEPO feedback loop implements the couplings for either selection problem \cite{oepo2020,cen2022oepo,opto2026}. The FPGA multiplies the pulse amplitudes $\mathbf a$ by the coupling matrix $\mathbf J$. MZM, Mach--Zehnder modulator. PD, photodetector. EA, electrical amplifier. BPF, bandpass filter.}\label{fig:workflow}
\end{figure}

\subsection{Improving statistical information through joint exchange}
An exchange $i$ removes $d_i\in\E$ and adds $a_i\notin\E$. For a set $S$ of exchanges, write $\E_S=(\E\setminus\{d_i:i\in S\})\cup\{a_i:i\in S\}$, with $\E_i$ and $\E_{ij}$ denoting one and two exchanges. The gain $\Delta_i=F(\E)-F(\E_i)$ is evaluated on the proposed network with information matrix
\begin{equation}
M(\E_i)=M(\E)-w_{d_i}b_{d_i}b_{d_i}^{\mathsf T}+w_{a_i}b_{a_i}b_{a_i}^{\mathsf T}.
\end{equation}
For each removal, we rank additions by decreasing gain. We screen the leading candidates for connectivity and absence of bridges. A greedy pass constructs a feasible batch of size $b$ from the leading exchanges. We retain this batch in the candidate pool and fill the remaining places in order of gain (Supplementary Section~S3).

Two exchanges are compatible if they remove distinct edges, add distinct edges and leave a connected, bridgeless network when applied together. For each compatible pair $(i,j)\in\mathcal P$, $i<j$, define $R_{ij}=F(\E_{ij})-F(\E)+\Delta_i+\Delta_j$. This correction measures how much the joint change differs from the sum of the two individual changes. With $z_i\in\{0,1\}$ indicating selection and $\mathcal I$ the incompatible pairs, we minimize
\begin{equation}
H_{\rm joint}=-\sum_i\Delta_i z_i+\sum_{(i,j)\in\mathcal P}R_{ij}z_i z_j
+\rho\sum_{(i,j)\in\mathcal I}z_i z_j+\lambda\left(\sum_i z_i-b\right)^2.
\end{equation}
The last two terms penalize conflicts and deviations from the requested batch size (Supplementary Section~S4). Pairwise compatibility alone does not guarantee that a larger batch preserves connectivity. We therefore verify the selected count and topology of the full proposal and recompute $F$ from its information matrix. A rejected proposal leaves the network unchanged and halves the batch limit, down to one.

The 100-ligand paired searches and scaling experiments require an improvement greater than $10^{-8}$. The paired searches stop after 30 iterations, five consecutive rejections or exhaustion of the candidate pool. In Fig.~\ref{fig:scaling_times}, CPU refinement after OEPO initialization stopped when a full scan found no feasible single exchange improving A by more than $10^{-8}$. Fedorov exchange (GPU) used the same rule at 100 and 200 ligands and stopped after three full scans at 500 ligands.

\subsection{Ising encoding and optoelectronic implementation}
Ising machines encode combinatorial optimization as a system of interacting binary spins and seek low-energy configurations that represent candidate solutions \cite{lucas2014,mohseni2022}. We use the Hamiltonian
\begin{equation}
H_{\rm Ising}(s)=\sum_{i<j}J_{ij}s_i s_j+\sum_i h_i s_i,\qquad s_i\in\{-1,+1\},
\label{eq:ising}
\end{equation}
where $J_{ij}$ specifies pairwise coupling and $h_i$ is a local bias. Under this sign convention, negative couplings favor aligned spins and positive couplings favor opposing spins; competing interactions create multiple local minima. The substitution $x_i=(s_i+1)/2$ maps a QUBO to this model. Physical Ising machines explore the resulting landscape through dynamics such as coupled oscillation or annealing. Coherent Ising machines have implemented programmable interactions using optical parametric oscillation and measurement feedback \cite{ising2016,mcmahon2016}.

An OEPO introduces parametric frequency conversion into an optoelectronic feedback cavity, combining fiber delay with microwave phase control \cite{oepo2020}. Under degenerate operation, a mixer and local oscillator establish two stable pulse phases, 0 and $\pi$, which encode spins $+1$ and $-1$. Time multiplexing accommodates many spins in one cavity, while microwave-phase encoding reduces direct sensitivity to the optical carrier phase \cite{cen2022oepo}. Programmable optoelectronic Ising machines establish interactions through ADC sampling, FPGA coupling computation and DAC feedback injection \cite{opto2026}. Figure~\ref{fig:workflow}b,c shows the phase encoding and feedback circuit.

\subsection{Molecular inputs and experimental design}
Ligands were drawn from 9,997 valid, structurally distinct molecules in the public TYK2 dataset used in an active learning campaign for free-energy calculations \cite{active2022}. A single random permutation of the molecules (seed 11) defined the subsets: the first 100, 200 and 500 molecules were selected, so each smaller set is contained in the larger sets. Tanimoto similarities $S_{ij}$ computed from 2,048-bit Morgan fingerprints of radius two \cite{rogers2010} define the edge-precision proxy $w_e=S_{ij}$; molecular free-energy labels are not used for selection or weighting. The candidate graph contains all ligand pairs, with an edge budget of $m=1.5n$ and the same reference molecule and reference-measurement precision $\gamma=0.5$ across methods.

We examined three aspects of network design. The 100-ligand searches started from one Ising-assisted cover to isolate the effects of the A and D criteria. The scaling study compared time to a reference A value at three network sizes. The 200-ligand solver comparison tracked networks from initialization through refinement under a fixed iteration budget. Supplementary Section~S5 gives the search settings and timing conventions.

\subsection{Comparators and evaluation metrics}
\textbf{Local selection.} We used CPU simulated annealing (SA) in D-Wave Ocean \cite{dwavesamplers} for fixed QUBOs and adaptive refinement. Each SA call drew 100 samples with 1,000 sweeps per sample. For each of 46 OEPO calls (22 coverage and 24 exchange), we ran SA on the same matrix with seeds 1, 2 and 3. Because some coverage matrices recurred, the 138 comparisons involved 27 distinct matrices and 81 distinct matrix--seed pairs. We checked feasibility and recomputed energies on the original matrix. SA met the reference energy criterion when $E_{\rm SA}\le E_{\rm OEPO}+10^{-6}$.

In Fig.~\ref{fig:results}, three CPU runs per objective shared the initial network, candidate generation and acceptance tests with the OEPO search. For a single exchange, the CPU chose the highest feasible gain directly. The OEPO workflow routed QUBOs by variable count even for a single exchange. For larger batches the CPU used an exact local solver or SA (Supplementary Section~S6, Table~S1).

\textbf{Scaling.} We compared Ising-assisted initialization and classical joint refinement with Fedorov exchange (GPU). After OEPO initialization, the CPU minimized each joint QUBO by enumerating batches of the prescribed size. Both workflows used the same weights, reference molecule, edge budget and topology constraints. The GPU implementation retains the Fedorov rule of selecting the best feasible single exchange. It precomputes weighted incidence rows, constructs and inverts candidate information matrices in double-precision batches, and checks improving candidates for connectivity and bridges. Mixed-integer linear programming (MILP) supplies the initial cover. We ran each workflow ten times at 100 and 200 ligands and once at 500 ligands, where the GPU search stopped after its third full scan.

Scaling comparisons assess the initialization and refinement time needed to reach the same reference A value, $A_{\rm ref}$. For 100 and 200 ligands, the reference is selected retrospectively as the largest endpoint across ten runs of each method, ensuring that all runs reach it. For 500 ligands, the reference is the endpoint of the third complete Fedorov exchange (GPU) scan. We used the first recorded iteration retaining a network with $A\leq A_{\rm ref}+10^{-8}$. We used unrounded thresholds and times to calculate first crossings and speedups. We report means and sample standard deviations for repeated runs.

Scaling-comparison timing includes model construction, initialization, refinement and associated communication, but excludes fingerprint precomputation and compilation warm-up. For the 500-ligand GPU run, we used cumulative active time through selection and recording of the third update, excluding pauses and shared-device waiting. Final networks are independently checked for edge budget, connectivity and bridgelessness, and their A and D criteria are recomputed from the information matrix.

\textbf{Solver comparison.} To examine the framework across solver architectures, we compared OEPO with the D-Wave Leap Hybrid binary quadratic model solver on 200 ligands with a 300-edge budget \cite{dwavehybrid}. OEPO was accessed through the Yupan Ising Cloud platform. S2049 and S4095 denote its optoelectronic Ising machine models supporting 2049 and 4095 fully connected Ising spins, respectively \cite{isingcloud2026}. Network optimization used S2049. Both solvers use the same edge weights, reference molecule, candidate generation and topology checks. Each constructs its own initial coverage network, followed by separate A- and D-directed searches. Each workflow ran once per objective and reached the iteration limit (50 for A, 10 for D). The Hybrid logs did not specify the numerical tolerance for accepting an update. Both workflows selected single exchanges directly and solved multi-exchange models with at most 16 variables locally by MILP. Each remote Hybrid call had a 3~s time limit (Supplementary Section~S5).

Initial-network construction is evaluated separately by solving the same 221-variable coverage QUBO five times with each of Hybrid, S2049 and S4095. Returned solutions are decoded, checked for feasibility and evaluated without local repair. MILP certifies the minimum coverage cost $c^\star$ over the 202 candidate links retained for augmentation. For each feasible solution of cost $c$, we report the relative gap $100(c-c^\star)/c^\star$.

For each trajectory in Fig.~\ref{fig:oepo_hybrid}a,b, we sum recorded local computation and solver execution times, counting coverage once and excluding communication and waiting. Hybrid execution includes cloud-side classical computation. The independent coverage experiment compares the time Hybrid spends accessing the quantum processing unit (QPU) with the core solve time of the OEPO system.

\section{Results}
\subsection{A- and D-directed refinement on a shared 100-ligand network}
Joint refinement improved both design criteria from a shared connected, bridgeless 150-edge network. Its initial objectives were A=511.873 and $D_{\rm info}$=9.179. A-directed refinement reduced the total variance to 327.743, a 36.0\% decrease. The reference measurement contributed $n/\gamma=100/0.5=200$ to both values. The summed variance of free-energy differences relative to the reference therefore fell from 311.873 to 127.743, a 59.0\% decrease.

\begin{figure}[!htbp]
\centering\includegraphics[width=\linewidth]{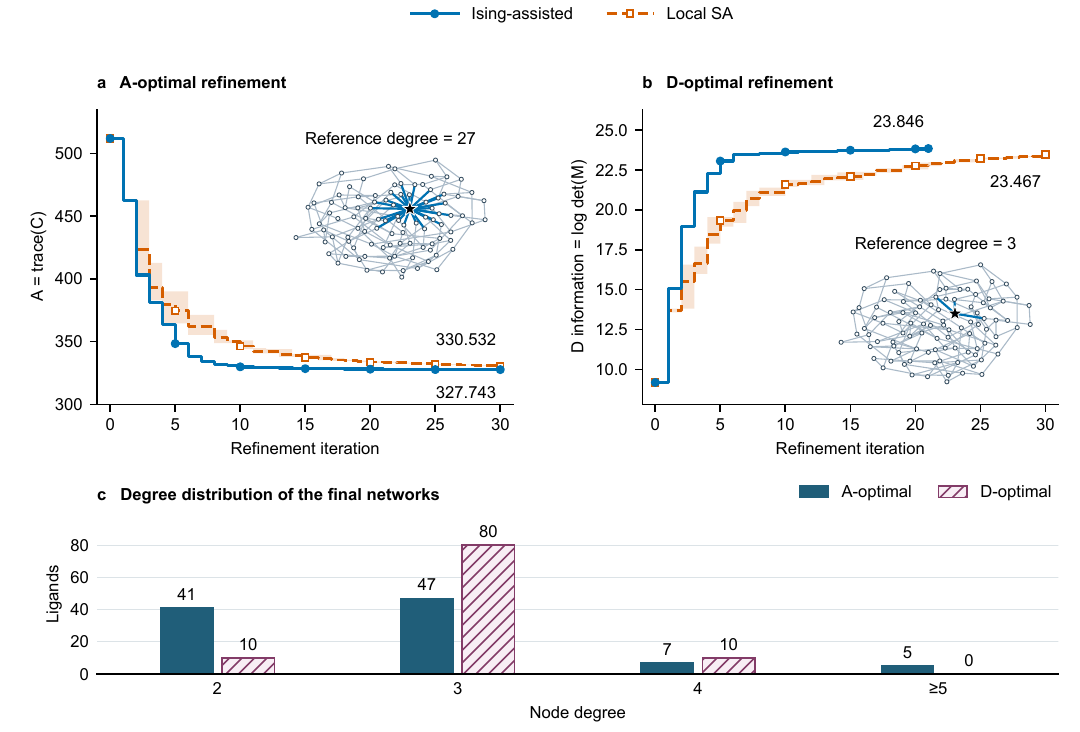}
\caption{\textbf{Refinement trajectories and final network topology for 100 ligands.} (a,b) A- and D-directed searches from the same bridgeless 150-edge network. Solid steps show one Ising-assisted run per objective. Dashed steps and shading show the mean and range of three local simulated annealing runs. Insets show the final Ising-assisted networks in a shared layout, with a star for the reference ligand and thick lines for its edges. (c) Bars show ligand counts by node degree for the A-directed (solid) and D-directed (hatched) networks, including the reference ligand.}\label{fig:results}
\end{figure}

D-directed refinement increased $D_{\rm info}$ to 23.846, a gain of 14.668 (Fig.~\ref{fig:results}). S2049 handled 15 of 30 A iterations and 9 of 21 D iterations. We solved the remaining subproblems locally. Both final networks retained all 100 ligands, 150 edges and bridgeless connectivity.

The two Ising-assisted networks shared 83 of their 150 edges. Both had a mean degree of three, but the reference ligand had 27 direct neighbors after A-directed refinement and only three after D-directed refinement (Fig.~\ref{fig:results}a,b). The difference extended beyond the reference ligand. In the A-directed network, 47 ligands had degree three and five had degree five or higher. In the D-directed network, 80 ligands had degree three and none had more than four neighbors (Fig.~\ref{fig:results}c).

Both objectives improved most in the first few iterations. From the same starting network, SA reached $A=330.532\pm0.604$ and $D_{\rm info}=23.467\pm0.051$ (mean $\pm$ sample standard deviation across three runs per objective, Fig.~\ref{fig:results}). The Ising-assisted search achieved a lower A and a higher $D_{\rm info}$ than all three corresponding SA runs. All six SA runs retained connected, bridgeless 150-edge networks after 30 iterations.

Across 138 paired comparisons, SA matched the corresponding OEPO energy once and returned higher energies in 137 cases. All 46 OEPO solutions and all 66 SA coverage solutions were feasible. Of the 72 SA exchange proposals, 54 met the batch size and topology constraints and 39 also improved the original objective at the corresponding network state.

\subsection{A-optimal computational cost and scaling}
We distinguish the cost of scoring one exchange neighborhood from the time required for the workflow to reach a reference A value. Let $q=n(n-1)/2$ and let $m$ be the edge budget. A complete selected--unselected neighborhood contains $m(q-m)$ exchanges. Fedorov exchange (GPU) forms and inverts an information matrix for each candidate, requiring $O(mn^2+n^3)$ arithmetic operations per exchange. A full scan therefore costs $O(m(q-m)(mn^2+n^3))$, which is $O(n^6)$ when $m=\Theta(n)$ and the candidate graph is complete. GPU batching increases numerical throughput.

The Ising-assisted workflow scores exchanges from the current network state and screens candidates before joint selection. At each iteration, at most 50 candidates enter the joint model and up to four exchanges can be accepted together.

The common thresholds were $A_{\rm ref}=329.027$ for 100 ligands and $639.679$ for 200 ligands. All ten runs of each method reached the corresponding threshold.

\begin{figure}[!htbp]
\centering\includegraphics[width=\linewidth]{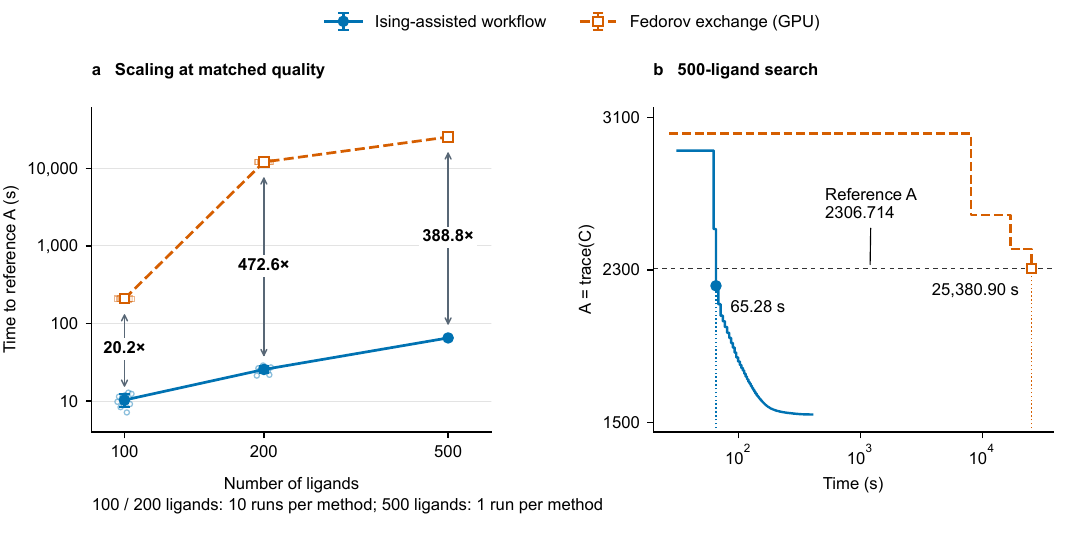}
\caption{\textbf{Time to matched A-optimal quality.} (a) Arrows show the speedup of the Ising-assisted workflow over Fedorov exchange (GPU), calculated as GPU time divided by workflow time at the same A threshold. At 100 and 200 ligands, ratios use mean times. Faint symbols show individual runs and error bars show sample standard deviations. At 500 ligands, each method contributes one run. (b) Retained A values for 500 ligands. The third and final GPU scan sets the threshold (dashed line). Dotted lines mark the first qualifying iteration in each workflow. Times include model construction, initialization, refinement and communication. The 500-ligand GPU time excludes pauses and shared-GPU waiting. Both time axes and the ligand-count axis are logarithmic.}\label{fig:scaling_times}
\end{figure}

At 100 ligands, the Ising-assisted workflow reached the reference A value in $10.32\pm1.91$ s compared with $208.64\pm2.62$ s for Fedorov exchange (GPU) (mean $\pm$ sample standard deviation, ten runs per method). At 200 ligands, the corresponding times were $25.58\pm2.45$ s and $12{,}087.41\pm27.75$ s. The ratios of mean times give workflow speedups of $20.2\times$ and $472.6\times$, respectively (Fig.~\ref{fig:scaling_times}a). Raising each reference threshold by 10\% reduced the corresponding ratios to $6.4\times$ and $207.9\times$ (Supplementary Table~S2).

At 500 ligands, the third and final GPU scan set the reference at $A=2306.714$. The Ising-assisted workflow crossed this threshold in its second refinement iteration, reaching $A=2217.294$ at 65.28 s. The GPU run took 25,380.90 s of active execution, excluding pauses and shared-GPU waiting. This single pair of runs gave a speedup of $388.8\times$ (Fig.~\ref{fig:scaling_times}b).

\subsection{OEPO and D-Wave Hybrid on 200-ligand networks}
\begin{figure}[!htbp]
\centering\includegraphics[width=\linewidth]{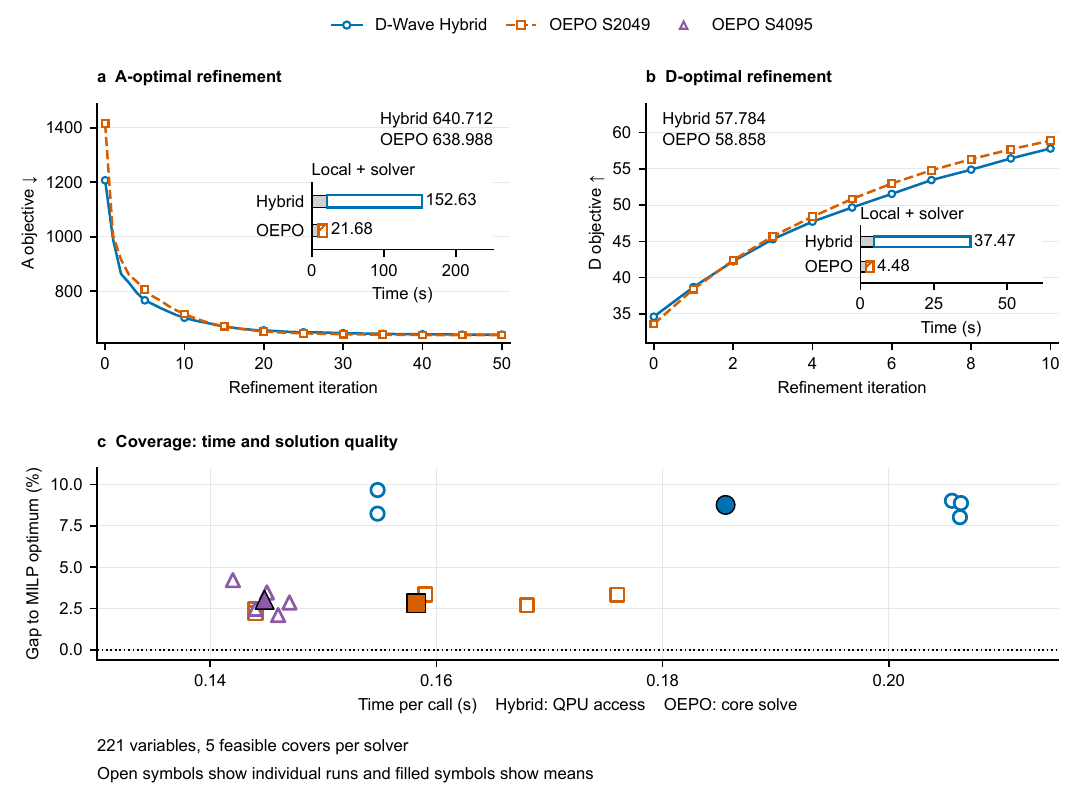}
\caption{\textbf{OEPO and D-Wave Hybrid on 200 ligands.} (a,b) A- and D-directed refinement from each solver's own coverage network. Each curve shows one run. Insets show recorded computation time, split into local processing (gray) and solver execution (outlined), including coverage once per run and excluding communication and waiting (Supplementary Section~S5). (c) Cost gap to the MILP optimum for the same coverage problem versus Hybrid QPU access time or OEPO core solve time. Open symbols show individual calls and filled symbols show means.}\label{fig:oepo_hybrid}
\end{figure}

Starting from their respective 200-ligand coverage networks, OEPO and Hybrid both improved the design objectives while preserving the 300-edge budget. A-directed refinement reduced A from 1415.243 to 638.988 with OEPO S2049 and from 1207.443 to 640.712 with Hybrid after 50 iterations (Fig.~\ref{fig:oepo_hybrid}a). After 10 iterations of D-directed refinement, $D_{\rm info}$ increased from 33.623 to 58.858 with OEPO and from 34.624 to 57.784 with Hybrid (Fig.~\ref{fig:oepo_hybrid}b). All four final networks were connected and bridgeless.

Recorded computation times, including coverage, were 21.68~s (OEPO) and 152.63~s (Hybrid) for A, and 4.48~s and 37.47~s, respectively, for D. Both D trajectories were still improving at iteration ten.

\begingroup\interlinepenalty=10000 All 15 covers were feasible (221 variables, Fig.~\ref{fig:oepo_hybrid}c). Mean cost gaps to the MILP optimum were 8.8\% for Hybrid, 2.8\% for S2049 and 3.0\% for S4095. Hybrid averaged 185.57~ms of QPU access per call. Mean OEPO core times were 158.20~ms (S2049) and 144.80~ms (S4095).\par\endgroup

\FloatBarrier

\section{Discussion}
Both 100-ligand designs improved on the initial network under both criteria, yet they allocated the same 150 edges differently. The A-directed design had lower total variance (327.743 versus 419.643), whereas the D-directed design had a larger log determinant (23.846 versus 13.759). The reference ligand had 27 neighbors in the A-directed design and three in the D-directed design (Fig.~\ref{fig:results}).

The single-reference model explains why these designs differ. Each edge incident on the reference provides a direct observation of one of the differences whose variances enter A. Other ligands can also benefit through paths that include that edge. For D-optimality, the matrix-tree theorem gives $\det M=\gamma\sum_T\prod_{e\in T}w_e$, where $T$ ranges over spanning trees of the selected network. At fixed $\gamma$, changing the identity of the reference leaves this expression unchanged. D-optimality favors networks with a large total weight of spanning trees. In this example, the resulting network distributed connections more evenly across ligands.

Exchange decisions interact because they can draw on the same paths through the network. Two attractive exchanges may compete for the same edge, or the first may reduce the information gained from the second. The joint QUBO encodes conflicts and pairwise changes in gain through programmable spin couplings \cite{opto2026}. Multiple exchanges accounted for 22 of 24 accepted updates in the A search and 12 of 14 in the D search. We tested the two selection policies locally from the same network with common scoring and acceptance rules (Supplementary Section~S6, Table~S1). After 30 iterations, joint selection with CPU annealing achieved a lower mean A than greedy single exchange (330.532 versus 336.510) and a higher mean log determinant (23.467 versus 21.808). Joint selection reached the greedy endpoints in fewer iterations but required more local refinement time.

The time ratios in Fig.~\ref{fig:scaling_times} reflect three workflow choices. The Ising-assisted workflow constructs the initial cover on the Ising machine, scores proposals from the current state and selects batches classically. Fedorov exchange (GPU) constructs its cover by MILP, recomputes a full matrix for each candidate and accepts one exchange per iteration. The largest time differences occur near the final variance thresholds, where small gains require additional scans (Supplementary Table~S2).

The two QUBOs place different demands on an optoelectronic Ising machine. Coverage required 108, 221 and 587 binary variables for 100, 200 and 500 ligands, respectively. The fixed edge budget couples every pair of free link variables. In refinement, candidate screening bounds the number of spins, while the couplings change with the selected network. A useful measure of solver performance in this setting is the time to obtain a feasible, improving batch at a fixed candidate pool and sampling budget \cite{hamerly2019,ronnow2014}.

The 200-ligand comparison illustrates how the role of the solver changes during design. All three solvers returned feasible covers in all five trials on the same matrix. During refinement, each accepted batch changed the next optimization problem. Despite starting from networks with A values of 1415.243 and 1207.443, OEPO and D-Wave Hybrid reached 638.988 and 640.712 after 50 iterations, respectively. The gap in total variance narrowed from 207.800 to 1.724 in these runs.

For a lead optimization campaign, the concentration of edges around a reference ligand makes its reliability especially important. A bridgeless network remains connected after the loss of any one transformation. An incorrect binding pose or protonation state can affect several transformations involving the same ligand \cite{mobley2017,mey2020}. Testing connectivity after removal of each ligand would identify such structural vulnerabilities. In practice, pilot FEP calculations could replace the similarity-based precision estimates used here with estimates of edge uncertainty. As new ligands enter the series, these estimates could guide which transformations to calculate next \cite{active2022,li2022network}.

\section{Conclusion}
An optoelectronic Ising machine can select both coverage links and coordinated exchanges in FEP networks. For 100 TYK2 ligands, A-directed refinement reduced total variance by 36.0\% and its network-dependent component by 59.0\%. D-directed refinement increased the log determinant from 9.179 to 23.846. At matched A thresholds, Ising-assisted coverage with classical refinement achieved speedups of $20.2\times$ and $472.6\times$ over Fedorov exchange (GPU) for 100 and 200 ligands, respectively, and $388.8\times$ in the single 500-ligand comparison.

For 200 ligands and 300 transformations, the OEPO-assisted workflow used 85.8\% less recorded computation time than D-Wave Hybrid and achieved lower total variance after 50 A-directed iterations (638.988 vs. 640.712). After 10 D-directed iterations, it achieved a higher log determinant (58.858 vs. 57.784) with 88.1\% less computation time.

\section*{Data and code availability}
The \href{https://github.com/google-research/google-research/blob/master/al_for_fep/tyk2_dataset/tyk2_fep.csv}{TYK2 dataset} from Google Research's \texttt{al\_for\_fep} project \cite{active2022} provided 9,997 valid, structurally unique molecules. Supplementary Section~S5 specifies the dataset version and sampling procedure. Please direct inquiries about code and run records to the corresponding authors.

\small
\setlength{\bibsep}{0.45pt}
\bibliographystyle{unsrtnat}
\bibliography{references}
\end{document}

%% file: authors.tex
\newcommand{\FEPAuthors}{\parbox{\dimexpr\textwidth-2\tabcolsep\relax}{\centering
\normalsize Xuelong Ma\textsuperscript{1,2,3,$\dagger$}, Bai Xue\textsuperscript{5,$\dagger$}, Zhentong Li\textsuperscript{1,2,3}, Mingjun Yang\textsuperscript{5,*},\\[3pt]
Qi Chen\textsuperscript{4}, Qingyi Yang\textsuperscript{6,*}, Gregory S. Steeno\textsuperscript{7}, Woodrow Burchett\textsuperscript{7},\\[3pt]
Christos Papalitsas\textsuperscript{8}, Ye Xiao\textsuperscript{1,4}, Jiaming Lyu\textsuperscript{9}, Michael A. Bellucci\textsuperscript{5}, Ming Li\textsuperscript{1,2,3,*}\\[9pt]
\footnotesize
\textsuperscript{1}State Key Laboratory of Optoelectronic Materials and Devices, Institute of Semiconductors, Chinese Academy of Sciences, Beijing 100083, China\par\vspace{2pt}
\textsuperscript{2}College of Materials Science and Opto-Electronic Technology, University of Chinese Academy of Sciences, Beijing 100049, China\par\vspace{2pt}
\textsuperscript{3}School of Electronic, Electrical and Communication Engineering, University of Chinese Academy of Sciences, Beijing 100049, China\par\vspace{2pt}
\textsuperscript{4}Beijing Ising Intelligent Technology Co., Ltd., Beijing 100101, China\par\vspace{2pt}
\textsuperscript{5}XtalPi Inc., 100 Chestnut Street, Fl 3, Somerville, MA 02143, USA\par\vspace{2pt}
\textsuperscript{6}Medicine Design, Pfizer Research and Development, Pfizer Inc., 1 Portland St, Cambridge, Massachusetts 02139, USA\par\vspace{2pt}
\textsuperscript{7}Data Sciences and Analytics, Pfizer Research and Development, Pfizer Inc., 445 Eastern Point Rd, Groton, Connecticut 06340, USA\par\vspace{2pt}
\textsuperscript{8}Pfizer Center for Digital Innovation, 55535, Thessaloniki, Greece\par\vspace{2pt}
\textsuperscript{9}Key Laboratory of the Ministry of Education for Optoelectronic Measurement Technology and Instrument, Beijing Information Science \& Technology University, Beijing 100192, China\par\vspace{2pt}
\vspace{4pt}\textsuperscript{$\dagger$}Xuelong Ma and Bai Xue contributed equally to this work.\par
\textsuperscript{*}Corresponding authors: Mingjun Yang (\href{mailto:mingjun.yang@xtalpi.com}{mingjun.yang@xtalpi.com});\par
Qingyi Yang (\href{mailto:qingyi.yang@pfizer.com}{qingyi.yang@pfizer.com}); Ming Li (\href{mailto:ml@semi.ac.cn}{ml@semi.ac.cn}).
}}
\author{\FEPAuthors}

%% file: main.bbl
\begin{thebibliography}{27}
\providecommand{\natexlab}[1]{#1}
\providecommand{\url}[1]{\texttt{#1}}
\expandafter\ifx\csname urlstyle\endcsname\relax
  \providecommand{\doi}[1]{doi: #1}\else
  \providecommand{\doi}{doi: \begingroup \urlstyle{rm}\Url}\fi

\bibitem[{Wang} et~al.(2015){Wang}, {Wu}, {Deng}, {Kim}, {Pierce}, {Krilov},
  {Lupyan}, {Robinson}, {Dahlgren}, {Greenwood}, {Romero}, {Masse}, {Knight},
  {Steinbrecher}, {Beuming}, {Damm}, {Harder}, {Sherman}, {Brewer}, {Wester},
  {Murcko}, {Frye}, {Farid}, {Lin}, {Mobley}, {Jorgensen}, {Berne}, {Friesner},
  and {Abel}]{wang2015}
Lingle {Wang}, Yujie {Wu}, Yuqing {Deng}, Byungchan {Kim}, Levi {Pierce}, Goran
  {Krilov}, Dmitry {Lupyan}, Shaughnessy {Robinson}, Markus~K. {Dahlgren},
  Jeremy {Greenwood}, Donna~L. {Romero}, Craig {Masse}, Jennifer~L. {Knight},
  Thomas {Steinbrecher}, Thijs {Beuming}, Wolfgang {Damm}, Ed~{Harder}, Woody
  {Sherman}, Mark {Brewer}, Ron {Wester}, Mark {Murcko}, Leah {Frye}, Ramy
  {Farid}, Teng {Lin}, David~L. {Mobley}, William~L. {Jorgensen}, Bruce~J.
  {Berne}, Richard~A. {Friesner}, and Robert {Abel}.
\newblock {Accurate and Reliable Prediction of Relative Ligand Binding Potency
  in Prospective Drug Discovery by Way of a Modern Free-Energy Calculation
  Protocol and Force Field}.
\newblock \emph{Journal of the American Chemical Society}, 137\penalty0
  (7):\penalty0 2695--2703, 2015.
\newblock \doi{10.1021/ja512751q}.

\bibitem[{Cournia} et~al.(2017){Cournia}, {Allen}, and {Sherman}]{cournia2017}
Zoe {Cournia}, Bryce {Allen}, and Woody {Sherman}.
\newblock {Relative Binding Free Energy Calculations in Drug Discovery: Recent
  Advances and Practical Considerations}.
\newblock \emph{Journal of Chemical Information and Modeling}, 57\penalty0
  (12):\penalty0 2911--2937, 2017.
\newblock \doi{10.1021/acs.jcim.7b00564}.

\bibitem[Wang et~al.(2013)Wang, Deng, Knight, Wu, Kim, Sherman, Shelley, Lin,
  and Abel]{wang2013rest}
Lingle Wang, Yuqing Deng, Jennifer~L. Knight, Yujie Wu, Byungchan Kim, Woody
  Sherman, John~C. Shelley, Teng Lin, and Robert Abel.
\newblock Modeling local structural rearrangements using {FEP/REST}:
  Application to relative binding affinity predictions of {CDK2} inhibitors.
\newblock \emph{Journal of Chemical Theory and Computation}, 9\penalty0
  (2):\penalty0 1282--1293, 2013.
\newblock \doi{10.1021/ct300911a}.

\bibitem[{Kiefer}(1959)]{kiefer1959}
J.~{Kiefer}.
\newblock {Optimum Experimental Designs}.
\newblock \emph{Journal of the Royal Statistical Society: Series B
  (Methodological)}, 21\penalty0 (2):\penalty0 272--304, 1959.
\newblock \doi{10.1111/j.2517-6161.1959.tb00338.x}.

\bibitem[{Yang} et~al.(2020){Yang}, {Burchett}, {Steeno}, {Liu}, {Yang},
  {Mobley}, and {Hou}]{yang2020}
Qingyi {Yang}, Woodrow {Burchett}, Gregory~S. {Steeno}, Shuai {Liu}, Mingjun
  {Yang}, David~L. {Mobley}, and Xinjun {Hou}.
\newblock {Optimal designs for pairwise calculation: An application to free
  energy perturbation in minimizing prediction variability}.
\newblock \emph{Journal of Computational Chemistry}, 41\penalty0 (3):\penalty0
  247--257, 2020.
\newblock \doi{10.1002/jcc.26095}.

\bibitem[{Liu} et~al.(2013){Liu}, {Wu}, {Lin}, {Abel}, {Redmann}, {Summa},
  {Jaber}, {Lim}, and {Mobley}]{lomap2013}
Shuai {Liu}, Yujie {Wu}, Teng {Lin}, Robert {Abel}, Jonathan~P. {Redmann},
  Christopher~M. {Summa}, Vivian~R. {Jaber}, Nathan~M. {Lim}, and David~L.
  {Mobley}.
\newblock {Lead optimization mapper: automating free energy calculations for
  lead optimization}.
\newblock \emph{Journal of Computer-Aided Molecular Design}, 27\penalty0
  (9):\penalty0 755--770, 2013.
\newblock \doi{10.1007/s10822-013-9678-y}.

\bibitem[{Pitman} et~al.(2023){Pitman}, {Hahn}, {Tresadern}, and
  {Mobley}]{himap2023}
Mary {Pitman}, David~F. {Hahn}, Gary {Tresadern}, and David~L. {Mobley}.
\newblock {To Design Scalable Free Energy Perturbation Networks, Optimal Is Not
  Enough}.
\newblock \emph{Journal of Chemical Information and Modeling}, 63\penalty0
  (6):\penalty0 1776--1793, 2023.
\newblock \doi{10.1021/acs.jcim.2c01579}.

\bibitem[{Ries} et~al.(2024){Ries}, {Gowers}, {Baumann}, {Swenson}, {Henry},
  {Eastwood}, {Alibay}, and {Mobley}]{konnektor2024}
Benjamin {Ries}, Richard~J. {Gowers}, Hannah~M. {Baumann}, David W.~H.
  {Swenson}, Michael~M. {Henry}, James R.~B. {Eastwood}, Irfan {Alibay}, and
  David {Mobley}.
\newblock {Konnektor: A Framework for Using Graph Theory to Plan Networks for
  Free Energy Calculations}.
\newblock \emph{Journal of Chemical Information and Modeling}, 64\penalty0
  (22):\penalty0 8396--8403, 2024.
\newblock \doi{10.1021/acs.jcim.4c01710}.

\bibitem[{Xu}(2019)]{diffnet2019}
Huafeng {Xu}.
\newblock {Optimal Measurement Network of Pairwise Differences}.
\newblock \emph{Journal of Chemical Information and Modeling}, 59\penalty0
  (11):\penalty0 4720--4728, 2019.
\newblock \doi{10.1021/acs.jcim.9b00528}.

\bibitem[{Li} et~al.(2022){Li}, {Li}, {Wang}, {Dou}, {Radak}, {Allen},
  {Sherman}, and {Xu}]{li2022network}
Pengfei {Li}, Zhijie {Li}, Yu~{Wang}, Huaixia {Dou}, Brian~K. {Radak}, Bryce~K.
  {Allen}, Woody {Sherman}, and Huafeng {Xu}.
\newblock {Precise Binding Free Energy Calculations for Multiple Molecules
  Using an Optimal Measurement Network of Pairwise Differences}.
\newblock \emph{Journal of Chemical Theory and Computation}, 18\penalty0
  (2):\penalty0 650--663, 2022.
\newblock \doi{10.1021/acs.jctc.1c00703}.

\bibitem[{Adjiashvili}(2017)]{tree2017}
David {Adjiashvili}.
\newblock {Beating Approximation Factor Two for Weighted Tree Augmentation with
  Bounded Costs}.
\newblock In \emph{Proceedings of the Twenty-Eighth Annual ACM-SIAM Symposium
  on Discrete Algorithms}, pages 2384--2399, 2017.
\newblock \doi{10.1137/1.9781611974782.157}.

\bibitem[{Lucas}(2014)]{lucas2014}
Andrew {Lucas}.
\newblock {Ising formulations of many NP problems}.
\newblock \emph{Frontiers in Physics}, 2, 2014.
\newblock \doi{10.3389/fphy.2014.00005}.

\bibitem[{Mohseni} et~al.(2022){Mohseni}, {McMahon}, and {Byrnes}]{mohseni2022}
Naeimeh {Mohseni}, Peter~L. {McMahon}, and Tim {Byrnes}.
\newblock {Ising machines as hardware solvers of combinatorial optimization
  problems}.
\newblock \emph{Nature Reviews Physics}, 4\penalty0 (6):\penalty0 363--379,
  2022.
\newblock \doi{10.1038/s42254-022-00440-8}.

\bibitem[Hao et~al.(2020)Hao, Cen, Guan, Li, Dai, Zhu, and Li]{oepo2020}
Tengfei Hao, Qizhuang Cen, Shanhong Guan, Wei Li, Yitang Dai, Ninghua Zhu, and
  Ming Li.
\newblock Optoelectronic parametric oscillator.
\newblock \emph{Light: Science \& Applications}, 9:\penalty0 102, 2020.
\newblock \doi{10.1038/s41377-020-0337-5}.

\bibitem[Cen et~al.(2022)Cen, Ding, Hao, Guan, Qin, Lyu, Li, Zhu, Xu, Dai, and
  Li]{cen2022oepo}
Qizhuang Cen, Hao Ding, Tengfei Hao, Shanhong Guan, Zhiqiang Qin, Jiaming Lyu,
  Wei Li, Ninghua Zhu, Kun Xu, Yitang Dai, and Ming Li.
\newblock Large-scale coherent ising machine based on optoelectronic parametric
  oscillator.
\newblock \emph{Light: Science \& Applications}, 11:\penalty0 333, 2022.
\newblock \doi{10.1038/s41377-022-01013-1}.

\bibitem[{Hu} et~al.(2026){Hu}, {Ren}, {Meng}, {Wang}, {Jiang}, {Wei}, {Xiao},
  {Li}, and {Li}]{opto2026}
Zhewen {Hu}, Yanbo {Ren}, Yao {Meng}, Tiejun {Wang}, Yanchen {Jiang}, Miaomiao
  {Wei}, Ye~{Xiao}, Zhentong {Li}, and Ming {Li}.
\newblock {Programmable optoelectronic Ising machine for optimization of
  real-world problems}.
\newblock \emph{Light: Science \& Applications}, 15\penalty0 (1):\penalty0 6,
  2026.
\newblock \doi{10.1038/s41377-025-02100-9}.

\bibitem[{Inagaki} et~al.(2016){Inagaki}, {Haribara}, {Igarashi}, {Sonobe},
  {Tamate}, {Honjo}, {Marandi}, {McMahon}, {Umeki}, {Enbutsu}, {Tadanaga},
  {Takenouchi}, {Aihara}, {Kawarabayashi}, {Inoue}, {Utsunomiya}, and
  {Takesue}]{ising2016}
Takahiro {Inagaki}, Yoshitaka {Haribara}, Koji {Igarashi}, Tomohiro {Sonobe},
  Shuhei {Tamate}, Toshimori {Honjo}, Alireza {Marandi}, Peter~L. {McMahon},
  Takeshi {Umeki}, Koji {Enbutsu}, Osamu {Tadanaga}, Hirokazu {Takenouchi},
  Kazuyuki {Aihara}, Ken-ichi {Kawarabayashi}, Kyo {Inoue}, Shoko {Utsunomiya},
  and Hiroki {Takesue}.
\newblock {A coherent Ising machine for 2000-node optimization problems}.
\newblock \emph{Science}, 354\penalty0 (6312):\penalty0 603--606, 2016.
\newblock \doi{10.1126/science.aah4243}.

\bibitem[{McMahon} et~al.(2016){McMahon}, {Marandi}, {Haribara}, {Hamerly},
  {Langrock}, {Tamate}, {Inagaki}, {Takesue}, {Utsunomiya}, {Aihara}, {Byer},
  {Fejer}, {Mabuchi}, and {Yamamoto}]{mcmahon2016}
Peter~L. {McMahon}, Alireza {Marandi}, Yoshitaka {Haribara}, Ryan {Hamerly},
  Carsten {Langrock}, Shuhei {Tamate}, Takahiro {Inagaki}, Hiroki {Takesue},
  Shoko {Utsunomiya}, Kazuyuki {Aihara}, Robert~L. {Byer}, M.~M. {Fejer}, Hideo
  {Mabuchi}, and Yoshihisa {Yamamoto}.
\newblock {A fully programmable 100-spin coherent Ising machine with all-to-all
  connections}.
\newblock \emph{Science}, 354\penalty0 (6312):\penalty0 614--617, 2016.
\newblock \doi{10.1126/science.aah5178}.

\bibitem[{Thompson} et~al.(2022){Thompson}, {Walters}, {Feng}, {Pabon}, {Xu},
  {Maser}, {Goldman}, {Moustakas}, {Schmidt}, and {York}]{active2022}
James {Thompson}, W~Patrick {Walters}, Jianwen~A {Feng}, Nicolas~A {Pabon},
  Hongcheng {Xu}, Michael {Maser}, Brian~B {Goldman}, Demetri {Moustakas},
  Molly {Schmidt}, and Forrest {York}.
\newblock {Optimizing active learning for free energy calculations}.
\newblock \emph{Artificial Intelligence in the Life Sciences}, 2:\penalty0
  100050, 2022.
\newblock \doi{10.1016/j.ailsci.2022.100050}.

\bibitem[{Rogers} and {Hahn}(2010)]{rogers2010}
David {Rogers} and Mathew {Hahn}.
\newblock {Extended-Connectivity Fingerprints}.
\newblock \emph{Journal of Chemical Information and Modeling}, 50\penalty0
  (5):\penalty0 742--754, 2010.
\newblock \doi{10.1021/ci100050t}.

\bibitem[{D-Wave Systems}(2026)]{dwavesamplers}
{D-Wave Systems}.
\newblock {dwave-samplers}: Classical samplers for binary quadratic models,
  2026.
\newblock URL
  \url{https://docs.dwavequantum.com/en/latest/ocean/api_ref_samplers/index.html}.
\newblock Ocean software documentation. Experiments used dwave-samplers 1.6.0
  and dimod 0.12.20; accessed 17 November 2026.

\bibitem[{D-Wave Quantum Inc.}(2026)]{dwavehybrid}
{D-Wave Quantum Inc.}
\newblock {Ocean SDK: Hybrid Samplers}.
\newblock
  \url{https://docs.dwavequantum.com/en/latest/ocean/api_ref_system/samplers.html},
  2026.
\newblock Accessed 25 November 2026.

\bibitem[{Beijing Ising Intelligent Technology Co.,
  Ltd.}(2026)]{isingcloud2026}
{Beijing Ising Intelligent Technology Co., Ltd.}
\newblock {Yupan Ising Cloud: S2049 and S4095 optoelectronic Ising machines}.
\newblock \url{https://www.isingq.com/news/69}, 2026.
\newblock Platform model announcement, 5 November 2026; accessed 27 November
  2026.

\bibitem[{Hamerly} et~al.(2019){Hamerly}, {Inagaki}, {McMahon}, {Venturelli},
  {Marandi}, {Onodera}, {Ng}, {Langrock}, {Inaba}, {Honjo}, {Enbutsu}, {Umeki},
  {Kasahara}, {Utsunomiya}, {Kako}, {Kawarabayashi}, {Byer}, {Fejer},
  {Mabuchi}, {Englund}, {Rieffel}, {Takesue}, and {Yamamoto}]{hamerly2019}
Ryan {Hamerly}, Takahiro {Inagaki}, Peter~L. {McMahon}, Davide {Venturelli},
  Alireza {Marandi}, Tatsuhiro {Onodera}, Edwin {Ng}, Carsten {Langrock},
  Kensuke {Inaba}, Toshimori {Honjo}, Koji {Enbutsu}, Takeshi {Umeki}, Ryoichi
  {Kasahara}, Shoko {Utsunomiya}, Satoshi {Kako}, Ken-ichi {Kawarabayashi},
  Robert~L. {Byer}, Martin~M. {Fejer}, Hideo {Mabuchi}, Dirk {Englund}, Eleanor
  {Rieffel}, Hiroki {Takesue}, and Yoshihisa {Yamamoto}.
\newblock {Experimental investigation of performance differences between
  coherent Ising machines and a quantum annealer}.
\newblock \emph{Science Advances}, 5\penalty0 (5):\penalty0 eaau0823, 2019.
\newblock \doi{10.1126/sciadv.aau0823}.

\bibitem[{R{\o}nnow} et~al.(2014){R{\o}nnow}, {Wang}, {Job}, {Boixo}, {Isakov},
  {Wecker}, {Martinis}, {Lidar}, and {Troyer}]{ronnow2014}
Troels~F. {R{\o}nnow}, Zhihui {Wang}, Joshua {Job}, Sergio {Boixo}, Sergei~V.
  {Isakov}, David {Wecker}, John~M. {Martinis}, Daniel~A. {Lidar}, and Matthias
  {Troyer}.
\newblock {Defining and detecting quantum speedup}.
\newblock \emph{Science}, 345\penalty0 (6195):\penalty0 420--424, 2014.
\newblock \doi{10.1126/science.1252319}.

\bibitem[{Mobley} and {Gilson}(2017)]{mobley2017}
David~L. {Mobley} and Michael~K. {Gilson}.
\newblock {Predicting Binding Free Energies: Frontiers and Benchmarks}.
\newblock \emph{Annual Review of Biophysics}, 46\penalty0 (1):\penalty0
  531--558, 2017.
\newblock \doi{10.1146/annurev-biophys-070816-033654}.

\bibitem[{Mey} et~al.(2020){Mey}, {Allen}, {Bruce Macdonald}, {Chodera},
  {Hahn}, {Kuhn}, {Michel}, {Mobley}, {Naden}, {Prasad}, {Rizzi}, {Scheen},
  {Shirts}, {Tresadern}, and {Xu}]{mey2020}
Antonia~S.J.S. {Mey}, Bryce~K. {Allen}, Hannah~E. {Bruce Macdonald}, John~D.
  {Chodera}, David~F. {Hahn}, Maximilian {Kuhn}, Julien {Michel}, David~L.
  {Mobley}, Levi~N. {Naden}, Samarjeet {Prasad}, Andrea {Rizzi}, Jenke
  {Scheen}, Michael~R. {Shirts}, Gary {Tresadern}, and Haufeng {Xu}.
\newblock {Best Practices for Alchemical Free Energy Calculations [Article
  v1.0]}.
\newblock \emph{Living Journal of Computational Molecular Science}, 2\penalty0
  (1):\penalty0 18378, 2020.
\newblock \doi{10.33011/livecoms.2.1.18378}.

\end{thebibliography}
